\documentclass[a4paper,UKenglish,cleveref,autoref,thm-restate]{lipics-v2021}
\usepackage{booktabs}
\usepackage{anyfontsize}

\hideLIPIcs  %

\title{A Space and Time Optimal Population Protocol for \texorpdfstring{$O(\Delta)$}{O(Δ)}-Colouring Graphs}

\author{Joel Rybicki}{Humboldt-Universität zu Berlin,  Germany}{joel.rybicki@hu-berlin.de}{https://orcid.org/0000-0002-6432-6646}{}
\author{Jakob Solnerzik}{Humboldt-Universität zu Berlin, Germany}{jakob.solnerzik.1@hu-berlin.de}{https://orcid.org/0009-0008-2584-2171}{}

\authorrunning{J. Rybicki and J. Solnerzik} %

\Copyright{Joel Rybicki and Jakob Solnerzik} %



\category{} %

\relatedversion{} %

\funding{This research was funded by the Deutsche Forschungsgemeinschaft (DFG, German Research Foundation) – Project number 539576251.}%

\EventEditors{Sayaka Kamei and Pierre Sutra}
\EventNoEds{2}
\EventLongTitle{30th International Conference on Principles of Distributed Systems (OPODIS 2026)}
\EventShortTitle{OPODIS 2026}
\EventAcronym{OPODIS}
\EventYear{2026}
\EventDate{December 9--11, 2026}
\EventLocation{Madrid, Spain}
\EventLogo{}
\SeriesVolume{401}
\ArticleNo{21}

\usepackage[linesnumbered,ruled,vlined]{algorithm2e}
\usepackage{bbm}

\renewcommand{\Pr}{\mathbb{P}}
\newcommand{\Exp}{\mathbb{E}}
\newcommand{\E}{{\rm I\kern-.3em E}}

\newcommand{\polyloglog}{\mathrm{polyloglog}}

\newcommand{\unif}{\mathrm{Uniform}}

\newcommand{\varname}[1]{\textup{\texttt{#1}}}

\newcommand{\colour}{\varname{colour}}

\newcommand{\coloringalgo}{\hyperref[alg: deterministic_colouring]{\textup{\texttt{Colouring}}}\xspace}
\newcommand{\stochasticcolouringalgo}{\hyperref[alg: stochastic_colouring]{\textup{\texttt{WarmupColouring}}}\xspace}

\newcommand{\B}{\mathcal{B}}

\newcommand{\indicator}[1]{\mathbbm{1}_{\left\{#1\right\}}}
\newcommand{\indicatore}[1]{\mathbbm{1}_{#1}}
\newcommand{\taus}{\tau}

\begin{document}
\nolinenumbers

\maketitle

\begin{abstract}
  We consider graphical population protocols for properly colouring the nodes of a graph with $n$ nodes and $m$ edges.
  For any graph with a known maximum degree $\Delta$, we give a protocol that finds an $O(\Delta)$-colouring in $\Theta(m \log n)$ steps in expectation and with high probability. 
  The protocol is asymptotically both space and time optimal. 
  In addition, it is self-stabilising. 
  To our knowledge, this is the first local symmetry-breaking problem on graphs with tight bounds on space and time complexity in the population protocol model.
\end{abstract}

\newpage

\section{Introduction}

Graph colouring is one of the most fundamental symmetry-breaking problems in distributed computing.
In this task, we are given a graph $G$ with maximum degree $\Delta$ and need to assign colours to the nodes such that no two adjacent nodes have the same colour.
Finding a colouring with an optimal number of colours is hard even in the centralised setting, so the typical goal in the distributed setting is to find a $(\Delta+1)$-colouring, or more generally an $O(\Delta)$-colouring, as such a colouring always exists and can be computed greedily. %

In this work, we investigate graph colouring in the population protocol model.
Population protocols model distributed systems consisting of highly resource-constrained, anonymous devices that interact asynchronously~\cite{angluin2006computation,aspnes2009introduction}.
In the standard synchronous models of distributed computing,
such as the LOCAL and CONGEST models, colouring has been extensively studied, e.g.,~\cite{linial1992locality,barenboim2013distributed,barenboim2021locally,maus_et_al:LIPIcs.DISC.2020.16,fraigniaud2016local,ghaffari2022deterministic}.
However, somewhat surprisingly, the complexity of graph colouring
remains largely open in the asynchronous population protocol model.

\subparagraph*{Graph colouring in population protocols.}
Local symmetry breaking has started to play an increasingly important role in designing efficient population protocols for sparse graphs~\cite{yokota2023near,rybicki2026near,Kanaya2024_Almost,BerenbrinkElsasserFriedetzkyGoetteHintzeKaaser2026}.
While early work on population protocols already investigated \emph{computability} of colouring problems~\cite{angluin2005stably,angluin_selfstabilising_2008}, there is far less work on investigating the \emph{complexity} of finding node colourings.
To our knowledge, the only work to give complexity bounds on finding a proper node colouring is the recent work by Kanaya, Eguchi, Sasada, and Inoue~\cite{Kanaya2024_Almost}. They gave a protocol that stabilises in $O(mn\log n)$ time using $n$ states and $n$ colours.

A related problem is 2-hop colouring, where the task is to assign distinct labels to the neighbours of each node~\cite{angluin_selfstabilising_2008,SudoOoshitaKakugawaMasuzawaDattaLarmore2019,Kanaya2024_Almost,rybicki2026near}.
Unfortunately, 2-hop colouring protocols suffer from high time and space complexity in graphs with large maximum degree, and use $\Omega(\Delta^2)$ colours. For example, the state-of-the-art 2-hop colouring protocol of Rybicki, Solnerzik, and Vacus~\cite{rybicki2026near} uses $2^{O(\Delta^2)}$ states and stabilises in $O(\Delta m \log n)$ time.

\subparagraph*{Our result.}

We give a new space and time optimal population protocol for $O(\Delta)$-colouring graphs.
The protocol is also self-stabilising.
Compared to the work of Kanaya et al.~\cite{Kanaya2024_Almost}, our protocol improves the time complexity by a factor of $\Theta(n)$, reduces the colour palette and space complexity from $\Theta(n)$ to $\Theta(\Delta)$, and requires only knowledge of the maximum degree~$\Delta$ instead of (an upper bound on) the number $n$ of nodes in the input graph.

\subsection{Population protocols on graphs}

Let $G = (V,E)$ be a simple graph with $n$ nodes and $m$ edges.
In the population protocol model, each node $v \in V$ represents an identical, anonymous computational device.
The edges represent pairs of nodes that can directly interact with one another.
We assume the \emph{stochastic scheduler} that is commonly used to study time complexity of population protocols.
The computation proceeds asynchronously in discrete time steps, where in each~step
\begin{enumerate}
  \item the scheduler samples an ordered pair $(u,v)$ of \emph{adjacent} nodes uniformly at random, and
  \item the sampled nodes $u$ and $v$ read each other's states and update their local states.
\end{enumerate}
After each time step, every node outputs a value depending only on its current state.

For each ordered interaction pair $(u,v)$, the node $u$ is called the initiator and the node $v$ the responder.
Note that without an initiator-responder distinction or some other form of symmetry-breaking information, such as local random bits, graph colouring cannot be solved even on a graph consisting of a single edge in the population protocol model.

\subparagraph*{Graph colouring.}
We consider the problem of properly colouring the nodes of the input graph $G = (V,E)$. For $ k \ge 1$, a labelling $f \colon V \to \{1, \ldots, k\}$ is a $k$-colouring of $G$ if for any $\{u,v\} \in E$ we have $f(u) \neq f(v)$.
That is, any two adjacent nodes must have different labels.
We investigate protocols that stabilise into configurations in which the outputs give a proper colouring of the graph $G$.
Below, we define what this formally means.

\subparagraph*{Stochastic schedules.}
Formally, a \emph{stochastic schedule} is a sequence $(\vec{e}_t)_{t > 0}$ of \emph{ordered} pairs, where each pair $\vec{e}_t = (u,v)$ is sampled independently and uniformly at random from the set of all ordered pairs of adjacent nodes. Equivalently, we can think of the scheduler as sampling an undirected edge $e_t \in E$ and a random bit $b_t \in \{0,1\}$ uniformly at random, where the random bit determines which of the two nodes is the initiator.
We write $\vec{e}$ when we emphasise that an edge is directed and $e$ when the edge is undirected.

\subparagraph*{Graph colouring protocols.}
Let $\mathcal{G}$ be a class of graphs with maximum degree $\Delta$. For $k \in \mathbb{N}$, a $k$-colouring population protocol on $\mathcal{G}$ is defined by a finite set $\Lambda$ of states, a state transition function $\Xi \colon \Lambda \times \Lambda \to \Lambda \times \Lambda$, and an output function $\mu \colon \Lambda \to \{1, \ldots, k\}$.
A configuration is a map $x \colon V \to \Lambda$. Given an initial configuration $x_0 \colon V \to \Lambda$ and a stochastic schedule $(\vec{e}_t)_{t > 0}$, an \emph{execution} is defined recursively for each $t \ge 0$ by
\[
  (x_{t+1}(u), x_{t+1}(v)) = \Xi(x_t(u), x_t(v)) \text{ for }  \vec{e}_{t+1} = (u,v),
\]
and $x_{t+1}(w) = x_t(w)$ for each $w \in V \setminus \{u,v\}$.

We say a configuration $y$ is \emph{reachable} from a configuration $x$ if $\Pr[x_t = y \mid x_0 = x ] > 0$ for some $t \ge 0$.
A configuration $x$ is \emph{stable} if any configuration $y$ reachable from $x$ satisfies $\mu \circ x = \mu \circ y$, that is,
the outputs remain unchanged by any future sequence of interactions.
A configuration $x$ is \emph{correct} if $(\mu \circ x) \colon V \to \{1, \ldots, k\}$ is a proper $k$-colouring of $G$.

\subparagraph*{Time and space complexity.}
The \emph{stabilisation time} of a protocol starting from the initial configuration $x_0$ is the minimum time $T$ to reach a stable and correct configuration.
We say that the protocol stabilises if $T < \infty$.
We say that a protocol finds a $k$-colouring if the protocol stabilises almost surely (i.e., with probability 1). %
A protocol is \emph{self-stabilising} if it finds a $k$-colouring
starting from any initial configuration $x_0 \colon V \to \Lambda$.
The \emph{space complexity} of a protocol is the number $|\Lambda|$ of states used by the protocol.

\subsection{Our main contribution}

In this work, we give a self-stabilising $O(\Delta)$-colouring protocol that is space- and time-optimal.

\begin{restatable}{theorem}{thmsamplingalgo} \label{thm: colouring with sampling}
  For any $\Delta \ge 1$,
  there exists a self-stabilising population protocol that uses $\Theta(\Delta)$ states and finds an $O(\Delta)$-colouring in $O(m \log n)$ steps in expectation and with high probability in any graph with maximum degree $\Delta$.
\end{restatable}

The above protocol significantly improves the time and space complexity of existing protocols and also achieves a much smaller colour palette; see \Cref{table:summary} for comparison to prior work. In short, we improve the stabilisation time of the state-of-the-art~\cite{Kanaya2024_Almost} by a factor of $\Theta(n)$ and reduce the colour palette and space complexity from $\Theta(n)$ to $\Theta(\Delta)$.

\subparagraph*{Optimality of the protocol.}
Our new protocol is trivially space-optimal in the worst case: any colouring protocol needs at least $\Omega(\Delta)$ states to encode the output, as there are graphs in which $\Delta+1$ colours are always needed.
Time-optimality of the protocol follows from a straightforward coupon collector argument: take any graph with $m \ge n$ edges and add $n$ isolated monochromatic edges to the graph.
The resulting graph has $\Theta(m)$ edges and it takes $\Theta(m \log n)$ time to sample the monochromatic edges and change the colour of at least one of the endpoints for each of these edges.
Alternatively, the construction of Rybicki et al.~\cite{rybicki2026near} for 2-hop colouring also gives an $\Omega(m \log n)$ time lower bound for vertex colouring. %

\subparagraph*{Starting point: random sampling.}
Our starting point is the following well-known sampling idea~\cite{johansson1999simple,luby1993removing,Bertschinger2020} adapted to the population protocol setting: when a conflict (i.e., monochromatic) edge is sampled, the initiator tries to sample a new colour from a fixed palette of size $\alpha\Delta$ for a suitably large $\alpha > 1$. After sampling a new colour, the number of conflicts decreases in expectation.
We use the number of conflict edges as a potential and perform drift analysis to show that in $O(m \log n)$ expected steps there are no more monochromatic edges.

Unfortunately, a naive implementation of the above idea in the population protocol model leads to a non-optimal protocol. First, to sample a new colour from the palette of size $\Theta(\Delta)$, the node needs $\Theta(\log \Delta)$ random bits. However, the only randomness a node gets in its interaction is a single bit indicating whether it was the initiator or the responder. Thus, a node would need to use $O(\log \Delta)$ interactions to collect the random bits by extracting them from the schedule.
Furthermore, the random bits are not independent of the random bits collected by its neighbours, and storing these collected random bits would increase the space complexity by a factor of $\Omega(\Delta)$ and the time complexity by a factor of $O(\log \Delta)$.

\subparagraph*{The key idea and main challenges.}
To save space, we proceed as follows. First, we treat each colour as a bitstring of length $\Theta(\log \Delta)$. When a node encounters a colour conflict, it clears its bitstring and enters a \emph{sampling phase}. During this phase, it appends to its bitstring the random bits given by the initiator-responder role assignment for each interaction. While sampling, monochromatic edges cannot trigger a new recolouring (resampling).

This protocol achieves optimal space complexity, but showing that the stabilisation time is also optimal requires carefully dealing with the many dependencies arising in the process.
To deal with these, we use drift analysis similarly to the recent 2-hop colouring analysis of Rybicki, Solnerzik, and Vacus~\cite{rybicki2026near}.
Their analysis is based on a block-wise drift argument and assumes that nodes have access to independent and uniform random bits.

We instead do a step-wise drift analysis.
In our potential function, we not only penalise conflict (i.e., monochromatic) edges, but also add penalties for nodes in their sampling phase.
This is necessary because an unstable configuration might have no conflict edges, but can be entirely made up of nodes in their sampling phase.
For these kinds of configurations, we still need to be able to prove a positive drift.
The main technical obstacle is the following.
When a node samples its last remaining bit and becomes non-sampling, then its new colour depends on all the previous steps in which it appended bits to its bitstring.
Hence, the (possible) creation of new incident conflict edges also depends on these previous interactions.
Therefore, we cannot simply condition on the entire history and then analyse a single time step going forward.
This would force us to assume a worst-case selection of the previously sampled bits, heavily influencing the change in potential within a single time step.
Instead, we let the entire history remain stochastic while analysing the change in potential.

\subsection{Related work}

The main prior work on colouring problems in the population protocol model is summarised in \Cref{table:summary}.
Most protocols vary slightly in their assumptions: what knowledge about the input graph is available (e.g., if the size of the graph and/or the maximum degree is known) and whether nodes can locally generate independent random bits or not.

\begin{table}[t]
  \centering
  \caption{Population protocols for different colouring tasks.
    The ``symmetry breaking'' column indicates whether interactions have an initiator-responder distinction or whether the nodes can create independent random bits.
    The ``known'' column refers to the information the protocol is given about the graph (family).
    Here, $N \ge n$ is an upper bound on the number of nodes, $\Delta$ is the maximum degree of the graph, and $\chi$ is the chromatic number of the graph.
  The protocols with no expected time bound are given under a non-deterministic rather than a stochastic scheduler, and hence come without bounds on the expected stabilisation time. The 2-hop colouring protocols can be adapted to give a proper colouring without significant changes to the asymptotic complexities.}
  \label{table:summary}
  \begin{tabular}{@{}llllll@{}}
    \toprule
    Problem & States & Expected time & Symmetry breaking & Known & Reference \\ \midrule
    $\chi$-colouring & $\chi$ & non-det. & initiator-responder & $\chi$ & Angluin et al.~\cite{angluin2005stably}  \\
    $N$-colouring & $O(N)$ & $O(mn\log n)$ & initiator-responder & $N$ & Kanaya et al.~\cite{Kanaya2024_Almost} \\
    $O(\Delta)$-colouring & $\Theta(\Delta)$ & $\Theta(m \log n)$ & initiator-responder & $\Delta$ & \textbf{New: this work} \\
    $(\Delta+1)$-colouring & $\Theta(\Delta)$ & $O(\Delta m \log n)$ & random bits & $\Delta$ & \textbf{New: this work} \\
    \midrule
    2-hop colouring & $2^{O(\Delta^2)}$ & non-det. & random bits & $\Delta$ & Angluin et al.~\cite{angluin_selfstabilising_2008} \\
    & $O(N^4)$ & $O(m n^2 \log n)$ & random bits & $N$ & Sudo et al.~\cite{SudoOoshitaKakugawaMasuzawaDattaLarmore2019} \\
    & $N^{O(\Delta)}$ & $O(mn)$ & random bits & $N, \Delta$ & Kanaya et al.~\cite{Kanaya2024_Almost} \\
    & $2^{O(\Delta^2)}$ & $O(\Delta m \log n)$ & random bits & $\Delta$ & Rybicki et al.~\cite{rybicki2026near}  \\
    \midrule
    colouring & Any & $\Omega(m \log n)$ & random bits & $G$ &  Rybicki et al.~\cite{rybicki2026near}  \\
    \bottomrule
  \end{tabular}
\end{table}

\subparagraph*{Colouring in the population protocol model.}
Early work on population protocols investigated the computability of colouring problems under the \emph{non-deterministic} scheduler~\cite{angluin2005stably,angluin_selfstabilising_2008}.
Angluin, Aspnes, Chan, Fischer, Jiang, and Peralta~\cite{angluin2005stably} gave a non-deterministic protocol that $d$-colours a $d$-colourable graph. Angluin, Aspnes, Fischer, and Jiang~\cite{angluin_selfstabilising_2008} gave a non-deterministic 2-hop colouring protocol that uses $2^{O(\Delta^2)}$ states.
We expect these protocols to have a fairly high stabilisation time given the way they use non-determinism.

More recently, different colouring problems have started to play an increasingly important role as subroutines for designing space-time efficient algorithms, particularly on sparse graphs~\cite{SudoOoshitaKakugawaMasuzawaDattaLarmore2019,yokota2023near,Kanaya2024_Almost,rybicki2026near}.
The most prominent of these is 2-hop colouring, where the requirement is that neighbours of each node have distinct colours. This allows nodes to distinguish between neighbours, but is slightly weaker than requiring a distance-2 colouring (i.e., nodes within distance 2 have distinct colours).
However, with minor changes the existing 2-hop colouring protocols can be adapted to give a proper (distance-2) colouring.

Unfortunately, 2-hop colouring tends to have high space and time complexities; see \Cref{table:summary}. This is because most fast protocols for 2-hop colouring are based on \emph{stamping}~\cite{angluin_selfstabilising_2008,SudoOoshitaKakugawaMasuzawaDattaLarmore2019,Kanaya2024_Almost,rybicki2026near}. The general idea is that each node stores a stamp -- typically a random bit -- for each of the $\Omega(\Delta^2)$ colours. When an interaction involving a node with colour $c$ happens, both nodes first check if their stamps for colour $c$ agree, and if not, at least one of the endpoints recolours itself.
Otherwise, both endpoints update their stamps to a commonly agreed new stamp. The use of stamps yields high space complexity, as a stamp needs to be stored for each possible colour. Alternatively, one can store fewer stamps to save space, but this typically comes with the cost of increased stabilisation time, such as in the 2-hop colouring protocol of Sudo, Ooshita, Kakugawa, Masuzawa, Datta, and Larmore~\cite{SudoOoshitaKakugawaMasuzawaDattaLarmore2019}.

The only prior work that specifically studies time and space complexity of colouring in population protocols is the recent work by
Kanaya et al.~\cite{Kanaya2024_Almost}. They gave a self-stabilising colouring protocol, which is remarkably simple: when a monochromatic edge is sampled, the initiator increments its colour by one modulo $N$, where $N \ge n$ is a known upper bound on the number of nodes. They showed that this protocol stabilises in $O(mn \log n)$ time.

\subparagraph*{Generation of random bits.}
Unlike most prior 2-hop colouring protocols,
our protocol does not assume that nodes have access to a stream of independent random bits. Instead, the randomness is extracted from the random initiator-responder assignment provided by the scheduler. %
Kanaya et al.~\cite{Kanaya2024_Almost} observed that given a proper colouring, in any interaction, the node with the larger colour can extract a uniform independent random bit by examining whether it is the initiator. %
Recently, Berenbrink, Elsässer, Friedetzky, Götte, Hintze, and Kaaser~\cite{BerenbrinkElsasserFriedetzkyGoetteHintzeKaaser2026} gave another way to extract uniform and independent random bits by using a black-white colouring process, which gives only an $O(1)$-state overhead on random-bit extraction, but with a sampling time depending on the minimum degree of the graph.

\subparagraph*{Colouring in LOCAL and CONGEST.}
The time complexity of both $O(\Delta)$-colouring and $(\Delta+1)$-colouring problems remains open in the widely studied synchronous LOCAL and CONGEST models. Linial~\cite{linial1992locality} showed a lower bound of $\Omega(\log^*n)$ synchronous rounds for 3-colouring cycles. The current state-of-the-art deterministic algorithms for these tasks run in $\tilde{O}(\log^{5/3}n)$ and $\tilde{O}(\sqrt{\Delta}) + \log^* n$ rounds~\cite{ghaffari2022deterministic,barenboim2021locally,fraigniaud2016local,maus_et_al:LIPIcs.DISC.2020.16}, whereas randomisation allows one to obtain protocols that run in only $\polyloglog n$ rounds~\cite{ghaffari2022deterministic}.

The state-of-the-art techniques for these models do not easily translate to the population protocol model. The lack of a common clock, the pairwise nature of interactions, and the inability to distinguish between neighbours a priori constrain the algorithm design choices. While one can in principle generate unique identifiers with randomness and/or simulate port numbers using 2-hop colouring, these techniques need a large state space.

However, our protocol closely resembles the classic $O(\log n)$-round sampling protocols of Luby~\cite{luby1993removing} and Johansson~\cite{johansson1999simple} for finding a $(\Delta+1)$-colouring by repeatedly sampling colours from a fixed colour palette. The main challenge of adapting these ideas to the population protocol setting is the limited number of states, asynchrony, and dependencies between the random bits used for sampling the colours.
For this, we employ a careful drift analysis that captures both the dependencies and the progress made by the protocol.

\subparagraph*{Decentralised colouring processes.}
A related line of work has studied asynchronous colouring processes on graphs motivated by randomised channel selection in wireless networks~\cite{bhartia2016iq,Bertschinger2020,chakrabarty2020decentralized}. Chakrabarty and de Supinski~\cite{chakrabarty2020decentralized} conjectured that an algorithm in which, at each time step, a node with colour conflicts is sampled uniformly at random and its colour is updated by sampling a colour from the colour palette $\{1, \ldots, \Delta+1\}$, stabilises in $O(n \log \Delta)$ steps. Bertschinger, Lengler, Martinsson, Meier, Steger, Truji\'c, and Welzl~\cite{Bertschinger2020} proved the conjecture using an elaborate drift analysis argument.

Unlike population protocols, the above decentralised colouring process is node-based rather than edge-based.
Our drift analysis is similar in spirit to the drift analysis of Bertschinger et al.~\cite{Bertschinger2020},
but our colouring process is different: in the population protocol model, \emph{edges} are sampled uniformly at random, instead of sampling a \emph{colour-conflicted} node uniformly at random.
Furthermore, in the population protocol model a node cannot detect whether its neighbourhood contains a conflict, or even know a priori how many neighbours it has.

\section{Preliminaries}

We now review some basic concepts we need from the theory of stochastic processes.

\subparagraph*{Measurability and filtrations.}
Let $(\Omega,\mathcal A,\Pr)$ be a probability space and let $\mathcal{F} \subseteq \mathcal A$ be a sub-sigma-algebra.
A random variable $Y \colon \Omega \to \mathbb R$ is $\mathcal F$-measurable if $\{Y \leq t\}\in\mathcal F$ for every $t\in\mathbb R$.
Intuitively, this means that the value of $Y$ can be completely determined by the information given in $\mathcal{F}$.

A (discrete-time) filtration is a sequence of sub-sigma-algebras $(\mathcal{F}_t)_{t \in \mathbb{N}_0}$ of $\mathcal{A}$ that satisfy $\mathcal{F}_i \subseteq \mathcal{F}_j$ for all $i \leq j$.
Intuitively, $\mathcal{F}_t$ describes the information available at time $t$;
the inclusion property describes that available information can only increase as time progresses.
A random variable $\tau\colon \Omega \to \mathbb N_0$ is said to be an $(\mathcal{F}_t)$-stopping time if $\{\tau \leq t\} \in \mathcal{F}_t$ for all $t\geq 0$, i.e.,
if the stopping criterion does not depend on any future information.

For any event $\mathcal{E} \subseteq \Omega$, we write $\mathbbm{1}_{\mathcal{E}}$ for the random indicator variable of this event, which is 1 if the event occurs and 0 otherwise.
We say that an event happens almost surely if it happens with probability one.

\subparagraph*{Conditional expectation.}
Let $X\colon\Omega\to\mathbb R$ be integrable, that is, $\Exp[|X|]<\infty$.
The conditional expectation of $X$ given $\mathcal F$ is an integrable, $\mathcal F$-measurable random
variable $Z$ satisfying $ \Exp[Z\mathbf 1_A]=\Exp[X\mathbf 1_A] \text{ for every }A\in\mathcal F$.
It always exists and is uniquely defined (up to $\Pr$-null sets);
we denote it by $\Exp[X\mid\mathcal F]$.
Intuitively, it is the best prediction of $X$ based on the information in $\mathcal F$.
We use the following properties, where all equalities hold almost surely:
\begin{itemize}
  \item \emph{Pulling out known factors.}
    If $Y$ is $\mathcal F$-measurable and $XY$ is integrable, then $\Exp[XY\mid\mathcal F] =Y \cdot \Exp[X\mid\mathcal F]$.
  \item \emph{Tower property.}
    If $\mathcal H\subseteq\mathcal F$, then $\Exp\big[\Exp[X\mid\mathcal F] ~\big|~\mathcal H \big]  =\Exp[X\mid\mathcal H].$
    Taking $\mathcal H=\{\varnothing,\Omega\}$ gives the law of total expectation: $ \Exp\big[\Exp[X\mid\mathcal F]\big]=\Exp[X]$.
\end{itemize}

\subparagraph*{Drift lemma.}

In our drift analysis, we use the following drift lemma, which is essentially a special case of the multiplicative drift theorem~\cite{DoerrMultiplicative12}.
The lemma can be easily derived from Markov's inequality, but we give the proof for the sake of completeness.

\begin{lemma}[Drift lemma] \label{lemma:drift-lemma}
  Let $0 < \delta < 1$ and $n,M \ge 2$.
  Suppose $(\Phi_t)_{t \ge 0}$ is a sequence of non-negative, real-valued random variables such that
  $\Exp[\Phi_t] \le (1-\delta)^t \cdot M$ for all $t \ge 0$ and $\Phi_t \neq 0 \implies \Phi_t \ge 1$.
  Let $T := \min\{t \ge 0 \mid \Phi_t = 0\}$ and $t^* := 1 + \frac{\ln (Mn)}{\delta}$. Then
  \[
    \Pr[T > t^*] \le \frac1n \qquad \text{and} \qquad \Exp[T] \le 2t^*.
  \]
\end{lemma}
\begin{proof}
  Using $1-\delta \le e^{-\delta}$ and $\delta(t^*-1) = \ln(Mn)$, we get
  \begin{equation} \label{eq: drift lemma 1}
    M(1-\delta)^{t^*-1} \le M e^{-\delta(t^*-1)} = M e^{-\ln(Mn)} = \frac1n.
  \end{equation}
  Because $\Phi_t \neq 0$ implies $\Phi_t \ge 1$,
  Markov's inequality now gives
  \begin{align*}
    \Pr[T > t^*] &\le \Pr[ \Phi_{\lceil t^* \rceil - 1} > 0] = \Pr[\Phi_{\lceil t^* \rceil -1} \geq 1] \leq \Exp[\Phi_{\lceil t^* \rceil-1}] \leq (1-\delta)^{t^*-1} \cdot M \le 1/n.
  \end{align*}
  Since $T$ is a non-negative, discrete random variable, we have
  \begin{align*}
    \Exp[T] &= \sum_{t \geq 0} \Pr[T > t]  \le t^* + 1 + \sum_{t \geq t^*} \Pr[T > t] \leq t^* + 1 + \sum_{t \ge t^*} (1-\delta)^t \cdot M \\
    &\leq t^* + 1 + M (1-\delta)^{t^*-1} \cdot \sum_{t \geq 0} (1-\delta)^{t} \leq t^* + 1 + \frac{1}{\delta} = t^* + 1 + \frac{t^*-1}{\ln(Mn)} \le 2 t^*. \qedhere
  \end{align*}
\end{proof}

\section{Warm-up: a colouring protocol with random bits}\label{sec:warmup}

As a warm-up, we consider in this section a simple colouring protocol under the assumption that a node can sample a uniformly random value from a set of size $O(\Delta)$. That is, we assume that the protocol has a \emph{probabilistic} transition function. In expectation, it suffices to have $O(\log \Delta)$ random bits per interaction. We remove this assumption in the next section.

\begin{theorem} \label{thm: stochastic colouring}
  For any $\Delta \ge 1$, there exists a self-stabilising protocol with a probabilistic transition function that computes an $O(\Delta)$-colouring in $O(m \log n )$ steps in expectation and with high probability using $O(\Delta)$ states.
\end{theorem}

\subparagraph*{The protocol.}
The idea of the protocol is straightforward. Every node $v \in V$ maintains a variable $\colour(v) \in \mathcal{C}$, and every time a monochromatic edge is sampled, we recolour one of the endpoints uniformly at random. The colours are sampled from the palette
\(
  \mathcal{C} := \{1, \ldots, \alpha \Delta\},
\)
where $1 + 1/\Delta \le \alpha \le 2$ is a fixed value and $\alpha \Delta$ an integer.

To distinguish the value at different time steps, we denote by $\colour_t(v)$ the value of $\colour$ maintained by $v$ at time $t$.
At every time step $t \ge 0$, node $v$ outputs $\colour_t(v)$.
We say that an edge $\{u,v\} \in E$ has a \emph{conflict} at time $t$ if $\colour_t(u) = \colour_t(v)$, i.e., the edge is monochromatic at time $t$.
In this case, we also refer to such an edge as a \emph{conflict edge}.
A formal description of this protocol is given in \Cref{alg: stochastic_colouring}.

\begin{algorithm} [ht]
  \DontPrintSemicolon
  \If{$\colour(u) = \colour(v)$}{
    $\colour(u) \gets X$, where $X$ is sampled uniformly at random from $\mathcal{C}$
  }
  \caption{$\stochasticcolouringalgo(u,v)$}
  \label{alg: stochastic_colouring}
\end{algorithm}

\subsection{Analysis of the protocol}

A configuration after $t$ steps is given by the map $\colour_t(\cdot)$.
It is easy to verify that a configuration is stable if and only if it gives a proper vertex colouring: the state of the system can only change if a monochromatic edge is sampled.
Since  $|\mathcal{C}| \ge \Delta+1$ for $\alpha \ge 1 + 1/\Delta$, a proper colouring -- and hence a stable configuration -- always exists.
We show that starting from any initial configuration, the protocol reaches a stable configuration quickly.

\subparagraph*{Stabilisation time.}
We now bound the stabilisation time $T$ of the protocol starting from an arbitrary initial configuration.
We use drift analysis on the number of conflict edges to upper-bound the expected value of $T$.
Let $\mathcal{E}_t(e)$ be the event that the edge $e \in E$ has a conflict at time $t$.
We define a potential function that tracks the number of conflict edges as
\begin{equation}\label{eq:random-bit-protocol-potential}
  \Phi_t := \sum_{e \in E} \indicatore{\mathcal{E}_t(e)},
\end{equation}
where $\indicatore{\mathcal{E}_t(e)}$ is the indicator variable for the event  $\mathcal{E}_t(e)$.
Since a configuration is stable if and only if it has no conflict edges, we have that the configuration is stable if and only if $\Phi_t = 0$.
Therefore, the stabilisation time of the protocol is given by $T = \min \{ t\geq0 \mid \Phi_t = 0\}$.

First, we derive a lower bound on the expected change of $\Phi$ within a single time step. This bounds the drift of the colouring process, and we can then apply the drift lemma to bound the stabilisation time.

\begin{lemma}\label{lemma:simple-drift-bound}
  For any time step $t \ge 0$, we have
  \[
    \Exp\left[\Phi_t - \Phi_{t+1} \mid \Phi_t \right] \ge \Phi_t \cdot  \frac{\alpha-1}{\alpha m} .
  \]
\end{lemma}
\begin{proof}
  Condition on $\vec{e}_{t+1} = (u,v)$ being the directed edge sampled at time $t+1$. We write
  \[
    \mathcal{R}_t = \{ \colour_t(u) = \colour_t(v)\}
  \]
  to denote the event that $\vec{e}_{t+1}$ is a conflict edge.
  This implies that a recolouring occurs at time $t$.
  Conditioned on $\mathcal{R}_t$, since the initiator $u$ gets recoloured, we have $\colour_{t+1}(u) \sim \unif(\mathcal{C})$.
  As the colours of the neighbours $v_1,\dots,v_k$ of $u$ are independent of $\colour_{t+1}(u)$, we get that
  \begin{align*}
    \Pr\big[\mathcal{E}_{t+1}(\{u,v_i\}) \mid \mathcal{R}_t \big] = \Pr\big[\colour_{t+1}(u) = \colour_{t+1}(v_i) \mid \mathcal{R}_t \big] = \frac{1}{|\mathcal{C}|}.
  \end{align*}
  Without loss of generality, assume that $v = v_1$.
  Then, by the definition of $\mathcal{R}_t$, we have $\Pr\big[\mathcal{E}_{t}(\{u,v_1\}) \mid \mathcal{R}_t \big] = 1$.
  Note that $\colour_t(w) = \colour_{t+1}(w)$ for all $w \neq u$, and hence, $\indicatore{\mathcal{E}_t(e)} = \indicatore{\mathcal{E}_{t+1}(e)}$ for all $e$ not incident to $u$.
  By linearity of expectation, we get
  \begin{align*}
    \Exp\big[\Phi_t - \Phi_{t+1} \mid \Phi_t,\mathcal{R}_t \big] &= \Exp\left[\sum_{e \in E} \left(\indicatore{\mathcal{E}_t(e)} - \indicatore{\mathcal{E}_{t+1}(e)}\right) ~\bigg|~ \Phi_t,\mathcal{R}_t \right] \\
    &= \Exp\left[ \sum_{i=1}^k \left(\indicatore{\mathcal{E}_t(\{u,v_i\})} - \indicatore{\mathcal{E}_{t+1}(\{u,v_i\})}\right) ~\bigg|~ \Phi_t,\mathcal{R}_t \right] \\
    &= \sum_{i=1}^k \left( \Pr\big[\mathcal{E}_t(\{u,v_i\}) \mid \Phi_t,\mathcal{R}_t \big] - \Pr\big[\mathcal{E}_{t+1}(\{u,v_i\}) \mid \Phi_t,\mathcal{R}_t  \big] \right) \\
    &\geq 1 - \frac{k}{|\mathcal{C}|}
    \geq 1 - \frac{\Delta}{|\mathcal{C}|} = 1 - \frac{1}{\alpha}.
  \end{align*}
  If $\mathcal{R}_t$ does not occur, no node changes its colour. In particular, this means that $\Exp[ \Phi_t - \Phi_{t+1} \mid \Phi_t, \bar{\mathcal{R}}_t] = 0$.
  Moreover, since $t$ is a recolouring step if and only if a conflict edge is sampled, we have $\Pr[\mathcal{R}_t \mid \Phi_t] = \Phi_t / m$.
  Now since the above bounds do not depend on $\vec{e}_{t+1}$,
  we obtain
  \begin{align*}
    \Exp\left[\Phi_t - \Phi_{t+1} \mid \Phi_t \right] &= \Pr[\mathcal{R}_t \mid \Phi_t] \, \Exp\left[\Phi_t - \Phi_{t+1} \mid \Phi_t, \mathcal{R}_t \right] + \Pr[\bar{\mathcal{R}}_t \mid \Phi_t] \, \Exp\left[\Phi_t - \Phi_{t+1} \mid \Phi_t, \bar{\mathcal{R}_t} \right] \\
    &= (\Phi_t/m) \cdot \Exp\left[\Phi_t - \Phi_{t+1} \mid \Phi_t, \mathcal{R}_t \right] \\
    &\geq \Phi_t \cdot \frac{\alpha - 1}{\alpha m}. \qedhere
  \end{align*}
\end{proof}

\begin{proof}[Proof of \Cref{thm: stochastic colouring}]
  The bound on the space complexity is immediate, as nodes only store colours in the set $\mathcal{C}$, which has size $\alpha \Delta \in O(\Delta)$.
  The protocol stabilises once there are no more conflict edges, i.e., at the first time $T$ such that $\Phi_T = 0$.
  Rearranging and iterating \Cref{lemma:simple-drift-bound} shows that
  \[
    \Exp[ \Phi_{t+1}  ] \le \left(1 - \frac{\alpha-1}{\alpha m} \right) \Exp[ \Phi_t  ]\le \left(1 - \frac{\alpha-1}{\alpha m} \right)^{t+1} \Exp[\Phi_0].
  \]
  Since $\Phi_t$ tracks the number of conflict edges, we have $\Phi_t \le m$ for all $t \ge 0$.
  Thus, the drift lemma (\Cref{lemma:drift-lemma}) gives us that the protocol stabilises in
  \(
    O\left(\tfrac{\alpha}{\alpha-1}  m\log n \right)
  \)
  steps in expectation and with high probability. Taking $\alpha := 2$ gives the bound.
\end{proof}

Furthermore, it is not hard to check that we can even obtain a $(\Delta+1)$-colouring by using $\alpha = 1+1/\Delta$ at the cost of an additional $\Delta$-factor in the stabilisation time.

\begin{corollary}
  There is a self-stabilising protocol with a probabilistic transition function that computes a $(\Delta+1)$-colouring in $O(\Delta m \log n)$ steps in expectation and with high probability using $O(\Delta)$ states.%
\end{corollary}

\section{A space- and time-optimal colouring without random bits}\label{sec:sampling}

In this section, we prove our main result.
We now drop the assumption that nodes can sample many random bits in a single interaction.
Instead, we design a new protocol in which nodes use the history of their initiator-responder assignments to generate new colours.
We show that this approach also yields an asymptotically optimal -- and simple -- protocol.

\thmsamplingalgo*

\subparagraph*{The protocol.}
In the protocol, every node $v \in V$ maintains a variable $\colour(v) \in \{0,1\}^{\leq r}$, which represents a (possibly empty) \emph{bitstring} of length at most $r$, where we define
\[ r := \lceil \log_2 \Delta \rceil + 2 \qquad \text{and} \qquad  q := 2^{r}.
\]
Thus, the colour palette has size $q$. For a bitstring $x$, we use $|x|$ to denote its length and write $x=\emptyset$ for the empty bitstring of length 0.
This bitstring is interpreted as a binary representation of some natural number; formally, the output function is defined as
\[
  \mu(x) := \sum_{i=1}^{|x|} x_i2^{i-1}.
\]
Consider a node $v$ that has $x=\colour_t(v)$ at time step $t \ge 0$. We say that $v$ is \emph{non-sampling} at time $t$ (i.e., it has a colour) if $|x|=r$. Otherwise, the node is \emph{sampling}. %
During an interaction, sampling nodes append a $0$ (resp.~$1$) to their bitstring whenever they are the initiator (resp.~responder) of an interaction.

Without loss of generality, we assume $G$ has no isolated nodes, as all isolated nodes are trivially properly coloured.
We say that the edge $\{u,v\}$ is a \emph{conflict edge} at time $t$ if $u$ and $v$ are non-sampling at time $t$ and $\colour_t(u) = \colour_t(v)$.
When a conflict edge is sampled, the initiator of the interaction completely clears its bitstring.
A formal description of this protocol is given in \Cref{alg: deterministic_colouring}.

\begin{algorithm} [htbp]
  \DontPrintSemicolon
  \If{$\colour(u) = \colour(v)$ \textup{\textbf{and}} $|\colour(u)| = |\colour(v)| = r$}{
    $\colour(u) \gets \emptyset$
  }
  \Else{
    \lIf{$|\colour(u)| < r$}{$\colour(u) \gets \big(\colour(u), 0\big)$}
    \lIf{$|\colour(v)| < r$}{$\colour(v) \gets \big(\colour(v), 1\big)$}
  }
  \caption{$\coloringalgo(u,v)$}
  \label{alg: deterministic_colouring}
\end{algorithm}

\subparagraph*{Stable configurations.}
Observe that a configuration is stable if every node is non-sampling (i.e., has a colour) and $\colour(u) \neq \colour(v)$ for all $\{u,v\} \in E$.
Conversely, consider a configuration that contains a conflict edge or a sampling node. Such a configuration cannot be stable: If it contains a sampling node, then let this node be the responder of the next interaction.
If it contains a conflict edge $\{u,v\}$, then let this edge be sampled twice in a row with directions $(u,v)$ and $(v,u)$.
In both cases, the responder changes its output, contradicting stability.
Therefore, a configuration is stable if and only if every node is non-sampling and $\colour(u) \neq \colour(v)$ for all $\{u,v\} \in E$.
We now derive an upper bound on the stabilisation time using a more involved drift argument.

\subsection{Potential function and drift analysis}

We now set up our drift analysis.
As in \Cref{sec:warmup}, we assign each configuration a potential that tracks how far away the configuration is from being stable.
Intuitively, there are two things that we need to  get rid of in order to stabilise: conflict edges and sampling nodes.
We penalise each of these and show that, on average, the potential decreases within a single time step.
However, some care is needed with choosing these penalties, and the analysis~is~non-trivial.

\subparagraph*{The potential.}
For any node $v$ and time step $t \ge 0$, we write $r_v(t) := r - \left|\colour_t(v)\right|$ for the number of bits remaining for $v$ at time $t$ before it has a colour (i.e., a complete bitstring of length $r$).
We denote the first time step at or after time $t$ in which $v$ completes its bitstring by
\(
  \tau(t,v) := \min\left\{t' \ge t ~\middle|~ r_v(t') = 0 \right\}. %
\)
Let $S_t := \{v \in V \mid r_v(t) > 0 \}$ be the set of sampling nodes at time $t$ and $\varepsilon := 1/1024$.
The penalty of a node $v \in S_t$ with $0 < \ell \le r$ remaining bits is defined as
\[
  A_v(\ell) := \deg(v)\left(1 - \frac{\varepsilon}{\deg(v)}\right)^{-\ell}.
\]
Intuitively, as nodes with a higher degree are more likely to be part of an interaction, i.e., they generate their bitstrings faster, we assign them a higher penalty to get a smooth expected decrease in the potential.
That is the reason for multiplying by the degree of the node.

Because the initial configuration is arbitrary,
some nodes may start with an adversarial partial bitstring.
To deal with this, we define the set of sampling nodes at time $t$ that have not yet completed their bitstring at least once as
$P_t := \{ v \in V \mid \tau(0,v) > t \}$. Note that $P_t \subseteq S_t$ and $P_{t+1} \subseteq P_t$, and that
$v \in P_t \setminus P_{t+1}$ means $v$ completes its initial bitstring~at~time~$t+1$.

For any $v \in V$, let $W_v := A_v(r)$ be the maximum penalty for a sampling node.
The set of conflict edges at time~$t$~is %
\( M_t := \{e \in E \mid e \text{ has a conflict at time }t\}. \)
The potential of a conflict edge $\{u,v\} \in M_t$ is now defined as
\[ C_{\{u,v\}} := \frac{\max\{W_u,W_v\}}{1-\varepsilon}. \]
Finally, we define our potential function as

\begin{equation} \label{eq: potential}
  \Phi_t :=
  \underbrace{\sum_{e \in M_t} C_e}_{\substack{\text{conflict}\\\text{edges}}}
  \; + \;
  \underbrace{\sum_{v \in S_t} A_v(r_v(t))}_{\substack{\text{sampling}\\\text{nodes}}}
  \; + \;
  \underbrace{\frac{q}{3}\sum_{v \in P_t} A_v(r_v(t))}_{\substack{\text{surcharge for nodes still}\\\text{on their initial bitstring}}},
\end{equation}
which is the sum of the penalties of all conflict edges and sampling nodes.
Recall that $P_t \subseteq S_t$, so a node $v$ that has never completed a bitstring has a total penalty of $(1 + q/3)A_v(r_v(t))$.

\subparagraph*{Proof strategy.}
To perform drift analysis, we want to bound the change of the potential %
\begin{align*}
  D_t &:= \Phi_t - \Phi_{t+1} \\
  &= \left( \sum_{e \in M_t} C_e - \sum_{e \in M_{t+1}} C_e  \right) + \left( \sum_{v \in S_t} A_v(r_v(t)) - \sum_{v \in S_{t+1}} A_v(r_v(t+1))  \right) \\
  &\quad {}+ \frac{q}{3}\left( \sum_{v \in P_t} A_v(r_v(t)) - \sum_{v \in P_{t+1}} A_v(r_v(t+1))  \right).
\end{align*}
To facilitate the analysis,
we split the difference $D_t$ into four separate contributions:
\begin{enumerate}
  \item The change in potential when a conflict edge $e \in M_t$ is sampled at time $t+1$.
    Let $v$ be the initiator of this interaction.
    Then, $v$ resets its bitstring and the conflict at $e$ is resolved, i.e., $e \in M_t \setminus M_{t+1}$ and $v \in S_{t+1}\setminus S_t$.
    This motivates us to define
    \[ D_t^{\text{con}} := \sum_{e \in M_t \setminus M_{t+1}} C_e - \sum_{v \in S_{t+1} \setminus S_t} W_v.  \]
  \item The change in potential when a sampling node $v \in S_t$ is part of the interaction at time $t+1$ without completing its bitstring.
    Then,  $v$ remains sampling and we have $v \in S_t \cap S_{t+1}$.
    We define this contribution as
    \[ D_t^{\text{sam}} := \sum_{v \in S_t \cap S_{t+1}} \big(A_v(r_v(t)) - A_v(r_v(t+1))\big). \]
  \item The change in potential when a node $v \in S_t$ is part of the interaction at time $t+1$ and becomes non-sampling afterwards; that is, $v$ has a full bitstring at time $t+1$.
    As a result, $v$ is no longer sampling and we have $v \in S_t \setminus S_{t+1}$.
    However, as $v$ now has a colour, this might create new conflicts with adjacent nodes, in particular, the new conflict edges are in $M_{t+1}\setminus M_t$.
    We exclude all conflicts with nodes that have some bits from the initial configuration remaining in their bitstrings, i.e., conflict edges $e \in M_{t+1}$ with $e \cap (P_t \setminus P_{t+1}) \neq \emptyset$.
    We define this contribution as
    \[
      D_t^{\text{fin}} := \sum_{v \in S_t \setminus S_{t+1}} A_v(1)
      - \sum_{\substack{e \in M_{t+1}\setminus M_t \\ e \cap (P_t \setminus P_{t+1}) = \emptyset}} C_e .
    \]
  \item Since we also give an additional penalty to the sampling nodes that start with partial bitstrings, the remaining component of $D_t$ is
    \[
      D_t^{\text{ini}} := \frac{q}{3}\left( \sum_{v \in P_t} A_v(r_v(t)) - \sum_{v \in P_{t+1}} A_v(r_v(t+1)) \right)
      - \sum_{\substack{e \in M_{t+1}\setminus M_t \\ e \cap (P_t \setminus P_{t+1}) \neq \emptyset}} C_e .
    \]

\end{enumerate}
Rearranging the terms in $D_t$ yields
\begin{equation} \label{eq: difference contributions}
  D_t = D_t^{\text{con}} + D_t^{\text{sam}} + D_t^{\text{fin}} +  D_t^{\text{ini}}.
\end{equation}
We now analyse each of these contributions separately.

\subsection{Change in potential: sampling conflict edges}

We start by bounding the expected value of the change in potential that occurs when a conflict edge is sampled.
For the sake of the analysis, let $\mathcal{F}_t := \sigma(\vec{e}_1,\dots,\vec{e}_t)$ be the smallest $\sigma$-algebra that contains the entire schedule up to time $t$.

\begin{lemma} \label{lemma: chapter 3.2. lemma 1}
  We have
  \(\Exp\left[D_t^{\text{con}}\right] \geq \frac{\varepsilon}{m} \cdot \Exp\left[\sum_{e \in M_t} C_e\right].\)
\end{lemma}
\begin{proof}
  Fix some directed edge $\vec{e} = (u,v)$ and let $\vec{e}_{t+1}$ be the directed edge sampled at time $t+1$.
  Assume that $\vec e$ is sampled at time $t+1$, but does not have a conflict at time $t$, i.e., $\vec{e}_{t+1} = \vec e$ and $e \not\in M_t$.
  By the definition of the protocol, every conflict edge remains a conflict edge and every non-sampling node remains non-sampling, in particular, $M_t \subseteq M_{t+1}$ and $S_{t+1} \subseteq S_t$.
  Therefore, using that $M_t \setminus M_{t+1} = \emptyset$ and $S_{t+1} \setminus S_t = \emptyset$, we get
  \[ \Exp \big[ D_t^{\text{con}} ~\big|~ \mathcal{F}_t, \vec{e}_{t+1} = \vec{e}, e \not\in M_t \big] = 0. \]
  Now assume that $\vec e$ is sampled at time $t+1$, but also has a conflict at time $t$, i.e., $\vec{e}_{t+1} = \vec{e}$ and $e \in M_t$.
  Then the initiator $u$ resets its bitstring at time $t+1$.
  Therefore, $e$ does not have a conflict at time $t+1$, i.e., $e \in M_t \setminus M_{t+1}$ and $u \in S_{t+1} \setminus S_t$.
  Note that multiple other conflicts, which are incident to $u$, might also be resolved.
  However, these only have a positive contribution to $D_t^{\text{con}}$ and can therefore be safely ignored.
  Thus, we obtain
  \begin{align*}
    \Exp \big[ D_t^{\text{con}} ~\big|~ \mathcal{F}_t, \vec{e}_{t+1} = \vec e, e \in M_t \big] &\geq C_e - W_u \\
    &= \frac{\max\{W_u,W_v\} - (1 - \varepsilon)W_u}{1 - \varepsilon}
    \geq \frac{\varepsilon \max\{W_u,W_v\}}{1 - \varepsilon} = \varepsilon C_e.
  \end{align*}
  Now we bound the expected value of $D_t^{\text{con}}$.
  As the edges in the schedule are sampled independently from each other, we have $\Pr[\vec{e}_{t+1} = \vec{e} \mid \mathcal{F}_t] = 1/(2m)$.
  Using the law of total expectation and the fact that $M_t$ is $(\mathcal{F}_t)$-measurable, we obtain
  \begin{align*}
    \Exp \left[ D_t^{\text{con}} \mid \mathcal{F}_t \right] &= \sum_{e \in E} \Pr[e_{t+1} = e \mid \mathcal{F}_t] \cdot \Exp [D_t^{\text{con}} \mid \mathcal{F}_t, e_{t+1} = e] \\
    &= \sum_{e \in E} \frac{1}{m} \cdot \Exp [D_t^{\text{con}} \mid \mathcal{F}_t, e_{t+1} = e] \\
    &= \frac{1}{m} \sum_{e \in M_t}  \Exp [D_t^{\text{con}} \mid \mathcal{F}_t, e_{t+1} = e]
    \geq \frac{\varepsilon}{m} \cdot \sum_{e \in M_t} C_e.
  \end{align*}
  Taking expected values on both sides and using the tower property concludes the proof.
\end{proof}

\subsection{Change in potential: sampling a bit}

We now bound the expected value of the change in potential when a node samples a bit without completing its bitstring.
\begin{lemma} \label{lemma: chapter 3.2. lemma 2}
  We have
  \[\Exp\left[D_t^{\text{sam}}\right] = \frac{\varepsilon}{m} \cdot \Exp \left[\sum_{\substack{v \in S_t \\ r_v(t) > 1} }  A_v(r_v(t))\right].\]
\end{lemma}
\begin{proof}
  Let $e_{t+1}$ be the undirected edge sampled at time $t+1$.
  Let $v \in S_t$ be a sampling node at time $t$ that has at least two bits remaining to complete its bitstring, i.e., $r_v(t) > 1$.
  Assume that $v \not\in e_{t+1}$.
  Then $v$ does not change its state at this time. In particular, $r_v(t+1) = r_v(t)$, and therefore, $A_v(r_v(t)) - A_v(r_v(t+1)) = 0$.
  Now assume that $v \in e_{t+1}$.
  Then $v$ appends a new bit to its bitstring, in particular, $r_v(t+1) = r_v(t) - 1 \geq 1$.
  We get
  \begin{align}
    A_v(r_v(t)) - A_v(r_v(t+1)) &= \deg(v) \cdot \left( \left( 1- \frac{\varepsilon}{\deg(v)} \right)^{-r_v(t)} - \left( 1- \frac{\varepsilon}{\deg(v)} \right)^{-r_v(t) + 1} \right) \nonumber \\
    &= A_v(r_v(t)) \cdot \frac{\varepsilon}{\deg(v)}. \label{eq:diff-calc}
  \end{align}
  Under both assumptions, we have that $r_v(t) > 1$ and $r_v(t+1) \geq 1$, in particular, $v \in S_t \cap S_{t+1}$.
  Therefore, it follows that
  \begin{align*}
    D_t^{\text{sam}} &= \sum_{v \in S_t \cap S_{t+1}}  \big(A_v(r_v(t)) - A_v(r_v(t+1))\big)
    = \sum_{\substack{v \in S_t \\ r_v(t) > 1}} \indicator{v \in e_{t+1}} \cdot \frac{\varepsilon}{\deg(v)} \cdot A_v(r_v(t)).
  \end{align*}
  Recall that $\mathcal{F}_t$ contains the entire schedule up to time $t$.
  As the edges in the schedule are sampled independently at each time step, we have $\Exp\left[\indicator{v \in e_{t+1}}~\middle|~ \mathcal{F}_t\right] = \deg(v)/m$.
  Using that $S_t$ and $r_v(t)$ are $(\mathcal{F}_t)$-measurable, we obtain
  \begin{align*}
    \Exp\left[D_t^{\text{sam}}\mid  \mathcal{F}_t\right] &= \sum_{\substack{v \in S_t \\ r_v(t) > 1}} \Exp\left[\indicator{v \in e_{t+1}}~\middle|~ \mathcal{F}_t\right] \cdot \frac{\varepsilon}{\deg(v)} \cdot A_v(r_v(t)) \\
    &= \sum_{\substack{v \in S_t \\ r_v(t) > 1}} \frac{\deg(v)}{m} \cdot \frac{\varepsilon}{\deg(v)} \cdot A_v(r_v(t))
    = \frac{\varepsilon}{m} \cdot \sum_{\substack{v \in S_t \\ r_v(t) > 1}} A_v(r_v(t)).
  \end{align*}
  Taking the expected value on both sides and using the tower property concludes the proof.
\end{proof}

\subsection{Change in potential: completing bitstrings}

Finally, we bound the expected value of the change in potential when a node completes its bitstring.
For any fixed time step $s \ge 0$, define
\(
  R_s(u) = \{\colour_s(u) = \emptyset\}
\)
to be the event that $u$ has an empty bitstring at time $s$.
For any $(\mathcal{F}_t)$-stopping time $s$, we denote by $\mathcal{H}_s$
the $\sigma$-algebra that contains the entire schedule $(\vec{e}_1,\dots,\vec{e}_s)$ up to time $s$ and the entire future schedule $(e_t)_{t>s}$ of \emph{undirected} edges selected by the scheduler. That is, we reveal the entire schedule, excluding the random orientations after time $s$.

\subparagraph*{Bounding the number of new conflicts.}
First, we need to bound the probability that a node creates a new conflict with one of its neighbours upon completing its bitstring and becoming non-sampling.
For this, we first consider two adjacent nodes such that one of them has an empty bitstring.
We show that their completed bitstrings -- completed meaning the first full bitstring they sample -- are the same with probability  at most $3/q$.

This is intuitively fairly obvious. However, the issue is that the two nodes  may never maintain these completed bitstrings at the same time.
To address this, we consider different generations of conflicts, where a generation ends when one of them resets its bitstring.
This yields a bound on the probability that two adjacent nodes conflict when one or both complete their bitstrings, as formalised in the next lemma.

\begin{restatable}{lemma}{boundnewconflict}
  \label{lemma: bound new conflict}
  Consider a fixed edge $\{u,v\}$ and let $\taus = \tau(s,u)$ be the first time step at which $u$ completes its bitstring after time $s\ge 0$.
  Then
  \(
    \indicatore{R_s(u)} \cdot \Pr\big[\{u,v\}\in M_\taus\mid\mathcal H_s\big] \leq \indicatore{R_s(u)} \cdot 3/q %
  \).
\end{restatable}

We defer the proof of \Cref{lemma: bound new conflict}
to \Cref{ssec:auxiliary}, as it is somewhat technical.
A straightforward calculation establishes the next bound, which we also give in \Cref{ssec:auxiliary}.

\begin{restatable}{lemma}{cebound} \label{eq: lemma_7 1}
  For any edge $e\in E$, we have $C_e \le q/3$.
\end{restatable}

Equipped with \Cref{lemma: bound new conflict} and \Cref{eq: lemma_7 1}, we can handle the last remaining case.

\begin{lemma} \label{lemma: chapter 3.2. lemma 3}
  We have
  \[ \Exp\left[ D_t^{\text{fin}} \right] \geq \frac{\varepsilon}{m} \cdot \Exp \left[ \sum_{\substack{v \in S_t \\ r_v(t) = 1}} A_v(1) \right]. \]
\end{lemma}
\begin{proof}
  Fix an edge $\{u,v\} \in E$ and
  write $\B_v := \{v \in S_t \setminus (S_{t+1} \cup P_t)\}$.
  If $v \in S_t \setminus P_t$, then at time $t$ node $v$ has completed its bitstring at least once before $t$ and is sampling.
  Therefore, it has a unique last reset time $1 \le i \le t$. If $v \notin S_{t+1}$, then we have $\tau(i,v) = t+1$.
  Let $Q_i \subseteq R_i(v)$ be the event that $v$ resets at time $i$, i.e., $\colour_{i-1}(v) \neq \colour_i(v) = \emptyset$. Then
  \(
    \mathbbm{1}_{\B_v} = \sum_{i=1}^{t} \mathbbm{1}_{Q_i} \cdot \indicator{\tau(i,v) = t+1},
  \)
  where at most one term is non-zero, as $v$ completes a bitstring between any two of its resets.
  Now $\mathbbm{1}_{Q_i}$ and $\mathbbm{1}_{Q_i} \cdot \indicator{\tau(i,v) = t+1}$ are $\mathcal{H}_i$-measurable, as the future schedule of undirected edges is enough to determine when $v$ completes its bitstring.
  Therefore, by \Cref{lemma: bound new conflict}, we~get
  \begin{align*}
    \Exp\left[\mathbbm{1}_{\B_v} \cdot \mathbbm{1}_{\{\{u,v\} \in M_{t+1}\}}\right] &= \Exp\left[ \sum_{i=1}^t \mathbbm{1}_{Q_i} \cdot
    \indicator{\tau(i,v) = t+1} \cdot \indicator{\{u,v\} \in M_{\tau(i,v)}} \right] \\
    &= \Exp\left[ \sum_{i=1}^t \mathbbm{1}_{Q_i} \cdot \indicator{\tau(i,v) = t+1} \cdot \Exp \left[\indicator{\{u,v\} \in M_{\tau(i,v)}}
    \middle| \mathcal{H}_i\right] \right]
    \leq \frac{3}{q} \, \Pr[\B_v].
  \end{align*}
  Write $N(v)$ for the neighbours of $v$.
  Using \Cref{eq: lemma_7 1}, it follows that
  \begin{align}
    \Exp\left[ \mathbbm{1}_{\B_v} \cdot \sum_{u \in N(v)} C_{\{u,v\}} \mathbbm{1}_{\{\{u,v\} \in M_{t+1}\}} \right] &\leq \frac{q}{3} \sum_{u \in
    N(v)} \Exp\left[\mathbbm{1}_{\B_v} \cdot \mathbbm{1}_{\{\{u,v\} \in M_{t+1}\}}\right] \nonumber \\
    &\leq \sum_{u \in N(v)} \Pr\left[\B_v\right] = \deg(v) \cdot \Pr\left[\B_v\right] \label{eq: lemma 7 5}.
  \end{align}
  As the definition of a conflict edge includes that a node must have a full bitstring, every new conflict is incident to a node in $S_t \setminus S_{t+1}$, and if that
  node lies in $P_t$, then it lies in $P_t \setminus P_{t+1}$.
  Hence every conflict edge subtracted in $D_t^{\text{fin}}$ is incident to a node $v$ for which $\B_v$ occurs, and \Cref{eq: lemma 7 5} yields
  \begin{align}
    \Exp[D_t^{\text{fin}}]
    &\geq \sum_{v \in V} \left( \Exp\left[ \mathbbm{1}_{\{v \in S_t \setminus S_{t+1}\}}A_v(1) \right] - \Exp\left[ \mathbbm{1}_{\B_v} \cdot
    \sum_{u \in N(v)} \mathbbm{1}_{\{\{u,v\} \in M_{t+1}\}} C_{\{u,v\}} \right] \right) \nonumber \\
    &\geq \sum_{v \in V} \Exp\big[ \mathbbm{1}_{\{v \in S_t \setminus S_{t+1}\}}A_v(1) - \deg(v)\cdot \mathbbm{1}_{\B_v} \big] \nonumber \\
    &= \sum_{v \in V} \Big( A_v(1) \cdot \Pr[v \in S_t \setminus S_{t+1}] - \deg(v) \cdot \Pr[\B_v] \Big). \label{eq: lemma 7 2}
  \end{align}
  For all $v \in S_t$ with $r_v(t) = 1$, using the independence of the sampled edges, we get
  \begin{align} \label{eq: lemma 7 3}
    \Pr\big[v \in S_t \setminus S_{t+1} ~\big|~ r_v(t) = 1, v\in S_t\big]
    =  \Pr\left[ v \in e_{t+1} \right] = \deg(v)/m.
  \end{align}
  Similarly, $\Pr\big[\B_v ~\big|~ r_v(t) = 1, v \in S_t \setminus P_t\big] = \deg(v)/m$.
  By definition of $A_v(1)$, we have
  \begin{align}
    A_v(1) &= \deg(v)\left(1 - \frac{\varepsilon}{\deg(v)}\right)^{-1} %
    \iff~ \varepsilon A_v(1) = \deg(v)\big( A_v(1) - \deg(v) \big)  \label{eq: lemma 7 4}.
  \end{align}
  Then, using \Cref{eq: lemma 7 2,eq: lemma 7 3,eq: lemma 7 4} and $\deg(v) \ge 1 > \varepsilon$,  it follows that
  \begin{align*}
    \Exp\left[D_t^{\text{fin}}\right] &\geq \sum_{v \in V} \Big( A_v(1) \cdot \Pr[v \in S_t \setminus S_{t+1}] - \deg(v) \cdot \Pr[\B_v] \Big) \\
    &= \Exp\left[\sum_{\substack{v \in S_t \setminus P_t\\ r_v(t)=1}} \frac{\deg(v)}{m} \cdot \big(A_v(1) - \deg(v)\big) + \sum_{\substack{v \in
    P_t\\ r_v(t)=1}} \frac{\deg(v)}{m} \cdot A_v(1) \right] \\
    &\geq \frac{\varepsilon}{m} \cdot \Exp \left[\sum_{\substack{v \in S_t\\ r_v(t)=1}} A_v(1)\right]. \qedhere
  \end{align*}
\end{proof}

\begin{lemma}\label{lemma init}
  We have \(
    \Exp[D_t^{\text{ini}}] \ge \frac{\varepsilon}{m}\cdot\frac{q}{3}\cdot
    \Exp\left[\sum_{v \in P_t} A_v(r_v(t))\right]
  \).
\end{lemma}
\begin{proof}
  Let $v \in P_t$ be a node that has not completed its bitstring by time $t$.
  It is involved in an interaction $e_{t+1}$ with probability $\deg(v)/m$.
  If it is not sampled, its penalty does not change.
  Whenever $v \in e_{t+1}$, the edge cannot be a conflict edge, because $v$ is still sampling.
  If $r_v(t) > 1$, then $v \in P_{t+1}$ and no new conflict edge incident to $v$ is created. This gives
  \[
    (q/3)(A_v(r_v(t)) - A_v(r_v(t+1))) = \frac{q}{3}A_v(r_v(t))\frac{\varepsilon}{\deg(v)}
  \]
  by the same calculation as in \Cref{eq:diff-calc}.
  If $r_v(t) = 1$, then $v$ completes its bitstring and creates at most $\deg(v)$ new conflict edges, each of potential at most $q/3$ by \Cref{eq:
  lemma_7 1}; their total potential is thus at most $(q/3)\deg(v)$.
  Using \Cref{eq: lemma 7 4}, we get in this case
  \[
    \frac{q}{3} \left(A_v(1) - \deg(v) \right) =     \frac{q}{3}A_v(1) \frac{\varepsilon}{\deg(v)}.
  \]
  Each conflict edge subtracted in $D_t^{\text{ini}}$ is incident to a node in $P_t \setminus P_{t+1}$, where an edge between two such nodes is
  double-counted (only weakening the bound).
  Combining the above gives
  \begin{align*}
    \Exp[D_t^{\text{ini}}] &\ge  \Exp\left[ \sum_{v \in P_t} \frac{\deg(v)}{m}  \frac{q}{3}A_v(r_v(t)) \frac{\varepsilon}{\deg(v)}  \right]
    = \frac{\varepsilon}{m} \cdot \frac{q}{3} \cdot  \Exp\left[\sum_{v \in P_t} A_v(r_v(t)) \right]. \qedhere
  \end{align*}
\end{proof}

\subsection{Proof of Theorem \ref{thm: colouring with sampling}}

Now we are ready to prove \Cref{thm: colouring with sampling}.

\thmsamplingalgo*

\begin{proof}[Proof of \Cref{thm: colouring with sampling}]
  The bound on the space complexity follows by observing that the state space satisfies
  \[
    \left| \{0,1\}^{\leq r}\right| = \sum_{i=0}^{r} 2^i = 2^{r+1} - 1 \le 2^{\log \Delta + 4} = 2^4 \Delta.
  \]
  To bound the stabilisation time, note that
  by \Cref{eq: difference contributions}, we have
  \(
    D_t = D_t^{\text{con}} + D_t^{\text{sam}} + D_t^{\text{fin}} + D_t^{\text{ini}}.
  \)
  Taking expected values and using \Cref{lemma: chapter 3.2. lemma 1,lemma: chapter 3.2. lemma 2,lemma: chapter 3.2. lemma 3,lemma init} yields
  \begin{align*}
    \Exp[D_t] &\geq \frac{\varepsilon}{m} \cdot \Exp\left[ \sum_{e \in M_t} C_e + \sum_{v \in S_t} A_v(r_v(t))  +  \frac{q}{3} \sum_{v \in P_t} A_v(r_v(t)) \right] =  \frac{\varepsilon}{m} \cdot \Exp[\Phi_t].
  \end{align*}
  Using $D_t = \Phi_t - \Phi_{t+1}$ and iterating, we get
  \begin{equation} \label{eq: thm2 1}
    \Exp[\Phi_{t+1}] \leq \left(1 - \frac{\varepsilon}{m}\right) \cdot \Exp[\Phi_t] \le \left(1-\frac{\varepsilon}{m}\right)^{t+1} \Exp[\Phi_0].
  \end{equation}
  Let $T := \min\{t \mid \Phi_t = 0\}$ be the first time step at which the potential reaches zero.
  Notice that $\Phi_t > 0$ if and only if $\Phi_t \geq 1$, because $C_e$ and $A_v(\ell)$ are both greater than 1.
  Additionally, as $\Phi_t = 0$ if and only if the configuration at time $t$ is stable, we have that $\Phi_t = 0$ implies $\Phi_{t'} = 0$ for all $t' \geq t$.
  Note that the potential $\Phi_t$ is always polynomially bounded, because
  \[
    \Phi_t = \sum_{e \in M_t} C_e + \sum_{v \in S_t} A_v(r_v(t)) + \frac{q}{3}\sum_{v \in P_t} A_v(r_v(t))  \in O(m\Delta + n\Delta + \Delta^2 n).
  \]
  In particular, with $\delta = \varepsilon/m$ and $M = Cn^4$ for a sufficiently large constant $C>0$, we have $\Exp[\Phi_0] \le M$, and
  the drift lemma (\Cref{lemma:drift-lemma}) gives the claimed $O(m \log n)$ bound on the  stabilisation time~$T$ in expectation and with high probability. %
\end{proof}

\bibliography{clean.bib}

\appendix

\section{The missing lemmas}\label{ssec:auxiliary}

We now give the proofs of the missing auxiliary lemmas.

\subsection{Proof of \texorpdfstring{\cref{eq: lemma_7 1}}{Lemma 9}}

\cebound*
\begin{proof}
  Consider the function
  \[ f(d) := \frac{d}{1 - \varepsilon} \cdot \left(1 - \frac{\varepsilon}{d}\right)^{-r}. \]
  By definition of $C_e$, we have that $C_e \leq \max_{d=1,\dots,\Delta} f(d)$.
  Consider the derivative
  \[ \frac{\partial}{\partial d} \big(\log f(d)\big) = \frac{d - (r+1)\varepsilon}{d(d-\varepsilon)}. \]
  The derivative is negative for $1 \leq d < (r+1)\varepsilon$, zero for $d = (r+1)\varepsilon$, and for $d > (r+1)\varepsilon$ it is positive.
  Therefore, $f$ is first decreasing and then becomes increasing, in particular, its maximum on $\{1,\dots,\Delta\}$ satisfies $\max_{d=1,\dots,\Delta} f(d) \leq \max\{f(1),f(q/4)\}$ by $q/4 \geq \Delta$.
  Using $\varepsilon = 1/1024$, calculation of $f(1)$ yields
  \[ f(1) = \left( 1- \varepsilon\right)^{-(r+1)} = (1 - \varepsilon)^{-3} \cdot \left( 1- \varepsilon\right)^{-r + 2} \leq \frac{4}{3} \cdot 2^{r-2} = \frac{q}{3}. \]
  Furthermore, using $r \leq 2^{r-1} = q/2$, Bernoulli's inequality, and $q/4 \geq \Delta$ gives
  \[
    f\left(\frac{q}{4}\right) = \frac{q}{4(1 - \varepsilon)} \cdot \left(1 - \frac{4\varepsilon}{q}\right)^{-r} \leq \frac{q}{4(1 - \varepsilon)} \cdot \left(1 - \frac{4\varepsilon}{q}\right)^{-q/2} \leq \frac{q}{4(1-\varepsilon)^3} \leq \frac{q}{3}.  \qedhere
  \]
\end{proof}

\subsection{Proof of \texorpdfstring{\Cref{lemma: bound new conflict}}{Lemma 8}}

We now prove the key technical lemma missing in the analysis of \Cref{sec:sampling}.
Before proving it, we need an auxiliary lemma.
The \emph{completed bitstring} of $w$ at time $t$ is defined as
\[ h_t(w) := \colour_{\tau({t,w})}(w). \]
The idea of the proof is fairly simple:  reveal all the information except that needed to determine the completed bitstring $X$ of $u$. In particular, $X$ remains uniformly distributed. Then each bit in the completed bitstring $Y$ of $v$ is either already revealed or determined by the randomness of $X$. We show that there exists at most one bitstring $X$ such that $Y$ is equal to $X$. Since $X$ is uniformly distributed, hitting this specific bitstring has probability $1/q$.
First, we show the following.

\begin{lemma} \label{lemma: 3.1 1}
  For any $\{u,v\} \in E$ and $s \ge 0$,
  we have
  \[
    \indicatore{R_s(u)} \cdot\Pr\left[h_s(u) = h_s(v) \mid \mathcal{H}_s \right] \leq \indicatore{R_s(u) }\cdot \frac{1}{q}.
  \] 
\end{lemma}
\begin{proof}
  As the inequality is trivially satisfied whenever $R_s(u)$ does not happen, we condition on $R_s(u)$ throughout the entire proof.
  Let $T_1,\dots,T_r$ be the next $r$ time steps after time $s$ at which $u$ is part of an interaction, i.e., define inductively
  \[ T_0 := s \qquad \text{and} \qquad T_{i+1} := \min\{t > T_i \mid u \in e_t\} \qquad \text{for all }i=0,\dots,r-1. \]
  Then the bits of the completed bitstring $h_s(u)$ are generated at time steps $T_1,\dots,T_r$.
  Let these bits be denoted by $X_1,\dots,X_r$, i.e., $X_i$ is $0$ (resp.~$1$) if and only if $u$ is the initiator (resp.~responder) of the interaction at time $T_i$.
  Then we have
  \[ X := (X_1,\dots,X_r) = h_s(u). \]
  Now consider the completed bitstring $Y := (Y_1,\dots,Y_r) = h_s(v)$ of $v$.
  We define a sigma-algebra that reveals enough information such that $Y$ is a deterministic function of $X$.
  Let $\mathcal{K} := \sigma\big((\vec{e}_t)_{t \not\in \{T_1,\dots,T_r\}}, (e_t)_{t \in \{T_1,\dots,T_r\}} \big)$ be the smallest sigma-algebra that reveals the entire schedule of undirected edges and all their directions except at time steps $T_1,\dots,T_r$.
  Then, each bit $Y_j$ is either $\mathcal{K}$-measurable or satisfies $Y_j = 1 - X_i$ for some $i=1,\dots,r$.
  Let $J := \{ j \mid Y_j(X) = 1 - X_i \text{ for some } i \}$ be the set that contains all indices of $Y$ that depend on $X$.
  Define a function $f \colon J \to \{1,\dots,r\}$ that maps the respective indices of $Y$ to the indices of $X$, i.e., $f(j) = i$ if $Y_j = 1 - X_i$.
  Notice that $J$ and $f$ are both $\mathcal{K}$-measurable.
  Therefore, when conditioning on $\mathcal{K}$, we have that $Y$ is a deterministic function $Y(X)$ of $X$.

  Conditional on $\mathcal{K}$, we show that $Y\colon \{0,1\}^r \to \{0,1\}^r$ has at most one fixed point, i.e., there exists at most one $x \in \{0,1\}^r$ such that $Y(x) = x$.
  For this, suppose there exist $x,x' \in \{0,1\}^r$ with $x \neq x'$ such that $Y(x) = x$ and $Y(x') = x'$.
  Let $D := \{i \mid x_i \neq x'_i \}$ contain the indices where $x$ and $x'$ differ.
  Consider some $j \in D$.
  By definition of $D$, using that $Y(x) = x$ and $Y(x') = x'$, it follows that $Y_j(x) = x_j \neq x'_j = Y_j(x')$; in particular, $j \in J$.
  Therefore, we have
  \[ x_j = Y_j(x) = 1 - x_{f(j)} \qquad \text{and} \qquad x'_j = Y_j(x') = 1 - x'_{f(j)}. \]
  Since $x_j \neq x'_j$, it follows $x_{f(j)} \neq x'_{f(j)}$, so $f(j) \in D$.
  Hence, $f(D) \subseteq D$.
  Additionally, by the chronological generation of the bitstrings, $f$ is a strictly increasing function.
  Therefore, since $D$ is finite, we have that $f\restriction_D$ is the identity.
  It follows
  \[ x_j = Y_j(x) = 1 - x_{f(j)} = 1-x_j, \]
  which is a contradiction.
  Therefore, $Y(x) = x$ for at most one $x \in \{0,1\}^r$.

  By the definition of $\mathcal{K}$, we reveal the entire schedule except the directions of the edges that influence $X$.
  Therefore, we have $X \mid \mathcal{K} \sim \unif\left(\{0,1\}^r\right)$.
  Therefore, using that $Y(\cdot)$ has at most one fixed point when conditioning on $\mathcal{K}$, we obtain
  \[ \Pr\big[h_s(u) = h_s(v) ~\big|~ \mathcal{K}\big] = \Pr\big[X = Y(X) ~\big|~ \mathcal{K}\big] \leq 2^{-r} = \frac{1}{q}. \]
  Using $\mathcal{H}_s \subseteq \mathcal{K}$ and the tower property, we conclude
  \[
    \Pr\big[h_s(u) = h_s(v) ~\big|~ \mathcal{H}_s\big] = \Exp\big[ \Pr[h_s(u) = h_s(v) \mid \mathcal{K}] ~\big|~ \mathcal{H}_{s}\big] \leq \frac{1}{q}. \qedhere
  \]
\end{proof}

In the next proof, we use the following form of Tonelli's theorem.

\begin{lemma}[Tonelli's theorem for sums]
  Suppose that $a_{ij} \ge 0$ for all $i,j \in \mathbb{N}$. Then
  \[
    \sum_{i \in \mathbb{N}} \sum_{j \in \mathbb{N}} a_{ij} = \sum_{j \in \mathbb{N}} \sum_{i \in \mathbb{N}} a_{ij}.
  \]
\end{lemma}

Now we bound the probability that $u$ and $v$ have a conflict at the time step at which $u$ completes its bitstring.

\boundnewconflict*
\begin{proof}
  As in the previous proof, the inequality is trivially satisfied whenever $R_s(u)$ does not happen.
  Therefore, we condition on $R_s(u)$ throughout the entire proof.
  For any $(\mathcal{F}_t)$-stopping time $\alpha$, we denote by
  \[
    \Pr_\alpha[ ~\cdot~ ] := \Pr[~\cdot \mid \mathcal{H}_\alpha] \qquad \text{and} \qquad \Exp_\alpha[~\cdot~] := \Exp[~\cdot \mid \mathcal{H}_\alpha]
  \]
  the conditional probability and conditional expectation with respect to $\mathcal{H}_\alpha$.
  We say that $x \in V$ \emph{resets} at time $t$ if $\colour_{t-1}(x) \neq \colour_t(x) = \emptyset$.
  Let the \emph{reset times} of $x$ that occur after time $s$ be inductively defined as
  \[
    \rho(x,0) := s  \qquad \text{and} \qquad \rho(x,i+1) := \min\{t > \rho(x,i) \mid x \text{ resets at time }t\},
  \]
  where we use the convention that $\min \emptyset = \infty$.
  Then, the number of resets of $x$ that occur between time steps $s$ and $\taus$ is given by
  \[
    R_x := \sum_{i = 1}^{\taus - s} \indicator{\rho(x,i) < \taus}.
  \]
  Let $x \in V$, let $y \in N(x)$, and let $i \geq 1$.
  We bound the probability that $x$ resets between time steps $s$ and $\taus$ at least $i$ times and the completion of its $i$th bitstring has a conflict with the completion of the bitstring of $y$.
  Since $s < \rho(x,i)$,  we have $\mathcal{H}_s \subseteq \mathcal{H}_{\rho(x,i)}$.
  Additionally, $\rho(x,i)$ is an $(\mathcal{F}_t)$-stopping time with $\colour_{\rho(x,i)}(x) = \emptyset$.
  Therefore, using \Cref{lemma: 3.1 1} and the tower property, we get
  \begin{align}
    \Exp_s\left[\indicator{\rho(x,i) < \taus} \cdot \indicator{h_{\rho(x,i)}(x) = h_{\rho(x,i)}(y)}\right] &= \Exp_s\bigg[\Exp_{\rho(x,i)}\left[\indicator{\rho(x,i) < \taus} \cdot \indicator{h_{\rho(x,i)}(x) = h_{\rho(x,i)}(y)}\right]\bigg] \nonumber \\
    &= \Exp_s\bigg[\indicator{\rho(x,i) < \taus} \cdot \Exp_{\rho(x,i)}\left[ \indicator{h_{\rho(x,i)}(x) = h_{\rho(x,i)}(y)}\right]\bigg] \nonumber \\
    &= \Exp_s\bigg[ \sum_{j=s}^\taus \indicator{\rho(x,i) = j} \cdot \Exp_{j}\left[ \indicator{h_j(x) = h_j(y)}\right]\bigg] \nonumber \\
    &\leq \frac1q \cdot \Exp_s\left[\indicator{\rho(x,i) < \taus}\right] = \frac1q \cdot \Pr_s\left[\rho(x,i) < \taus\right] \label{eq: lemm 4 1}.
  \end{align}
  Now we bound the expected value of $R_x$.
  Every conflict that causes a reset of $x$, which occurs between time steps $s$ and $\taus$, falls into one of two categories:
  either it is caused by the completion of two bitstrings from time $s$, or it is caused by the completion of two bitstrings from some reset time step of $x$ or some adjacent node.
  Note that resets that fall into the first category can happen at most once.
  Let $r_{\text{max}} := \max_{w \in V} \Exp_s[R_w]$.
  Note that $\taus - s$ is $(\mathcal{H}_s)$-measurable.
  Using this, Tonelli's theorem, $q \geq 4\Delta$, and \Cref{eq: lemm 4 1}, we get
  \begin{align}
    \Exp_s [R_x] &\leq \Exp_s\bigg[ 1 + \sum_{y \in N(x)} \sum_{i=1}^{\taus - s} \bigg( \indicator{\rho(y,i) < \taus} \cdot \indicator{h_{\rho(y,i)}(x) = h_{\rho(y,i)}(y)} \nonumber \\
    &\,~\quad\qquad + \indicator{\rho(x,i) < \taus} \cdot \indicator{h_{\rho(x,i)}(x) = h_{\rho(x,i)}(y)} \bigg)  \bigg] \nonumber \\
    &= 1 + \sum_{y \in N(x)} \sum_{i=1}^{\taus - s} \Exp_s\left[\indicator{\rho(y,i) < \taus} \cdot \indicator{h_{\rho(y,i)}(x) = h_{\rho(y,i)}(y)}\right] \nonumber \\
    &\qquad+  \sum_{i=1}^{\taus - s} \sum_{y \in N(x)}  \Exp_s\left[\indicator{\rho(x,i) < \taus} \cdot \indicator{h_{\rho(x,i)}(x) = h_{\rho(x,i)}(y)}\right] \nonumber \\
    &\leq 1 + \frac1q \cdot \left( \sum_{y \in N(x)} \sum_{i=1}^{\taus - s} \big(\Pr_s\left[\rho(y,i) < \taus\right]\big) +  \sum_{i=1}^{\taus - s} \sum_{y \in N(x)} \big(\Pr_s\left[\rho(x,i) < \taus\right]\big) \right) \nonumber \\
    &= 1 + \frac1q \cdot \left( \sum_{y \in N(x)} \big(\Exp_s[R_y]\big) + \deg(x) \cdot \Exp_s[R_x] \right) \nonumber \\
    &\leq 1 + \frac{2\Delta r_{\text{max}}}{q} \leq 1 + \frac{r_{\text{max}}}{2}. \nonumber
  \end{align}
  As this holds for all $x \in V$, it implies $r_{\text{max}} \leq 2$, and in particular, $\Exp_s[R_v] \leq 2$.
  Using this, Tonelli's theorem, and \Cref{lemma: 3.1 1}, we conclude
  \begin{align*}
    \Pr_s[\{u,v\} \in M_\taus] &\leq \Exp_s\left[\indicator{h_s(u) = h_s(v)}\right] + \sum_{i=1}^{\taus - s} \Exp_s\left[\indicator{\rho(v,i) <\taus} \cdot \indicator{h_{\rho(v,i)}(u) = h_{\rho(v,i)}(v)}\right] \\
    &\leq \frac{1}{q} + \frac{1}{q} \cdot \sum_{i=1}^{\taus - s} \Pr_s\left[\rho(v,i) < \taus \right]
    = \frac{1}{q} + \frac{1}{q} \cdot \Exp_s[R_v] \leq \frac{3}{q}. \qedhere
  \end{align*}
\end{proof}

\section*{AI disclosure}

We used Codex, ChatGPT (GPT-5.6) and Claude (Opus 5) to assist with copy-editing and optimising the proofs, particularly the potential function analysis in \Cref{sec:sampling}.  The authors verified the correctness and originality of all content, including references.

\end{document}